\documentclass[
aps,                          
preprint,
tightenlines,                 
12pts,                        
groupedaddress,               
superscriptaddress,           
preprintnumbers,              
floatfix,
nofootinbib,
titlepage,
showkeys,
showpacs
]{revtex4-2}

\usepackage[utf8]{inputenc}
\usepackage{epsfig,amsfonts,amsthm}
\usepackage{epstopdf}
\usepackage{amsfonts,amsmath,amssymb}
\usepackage{latexsym}
\usepackage{bm}             
\usepackage{bbm}
\usepackage{array}
\usepackage{comment}
\usepackage{hyperref}
\usepackage[compat=1.1.0]{tikz-feynman} 	
\usepackage{color}
\usepackage{pb-diagram}
\usepackage{slashed}
\usepackage{multirow}
\usepackage{cancel}
\usepackage{placeins}                       
\usepackage{diagbox}

\newcommand{\be}{\begin{equation}}
\newcommand{\ee}{\end{equation}}
\newcommand{\bea}{\begin{eqnarray}}
\newcommand{\eea}{\end{eqnarray}}

\def\lsim{\mathrel{\rlap{\lower4pt\hbox{\hskip1pt$\sim$}}
    \raise1pt\hbox{$<$}}}                
\def\gsim{\mathrel{\rlap{\lower4pt\hbox{\hskip1pt$\sim$}}
    \raise1pt\hbox{$>$}}}                

\usepackage{color}
\definecolor{myorange}{rgb}{1,0.5,0}

\begin{document}
%

\title{Pseudo-Goldstone Dark Matter from an O(N) multiplet}

\author{Sarah Farzand}
\email{sarah.farzand@helsinki.fi}
\affiliation{Department of Physics, University of Helsinki, 
                      P.O.Box 64, FI-00014 University of Helsinki, Finland}
\affiliation{Helsinki Institute of Physics, 
                      P.O.Box 64, FI-00014 University of Helsinki, Finland}

\author{Matti Heikinheimo}
\email{matti.heikinheimo@helsinki.fi}
\affiliation{Department of Physics, University of Helsinki, 
                      P.O.Box 64, FI-00014 University of Helsinki, Finland}
\affiliation{Helsinki Institute of Physics, 
                      P.O.Box 64, FI-00014 University of Helsinki, Finland}

\author{Kimmo Tuominen}
\email{kimmo.i.tuominen@helsinki.fi}
\affiliation{Department of Physics, University of Helsinki, 
                      P.O.Box 64, FI-00014 University of Helsinki, Finland}
\affiliation{Helsinki Institute of Physics, 
                      P.O.Box 64, FI-00014 University of Helsinki, Finland}

\begin{abstract}

\noindent
Pseudo-Goldstone dark matter is a well-motivated way to reconcile thermal freeze-out with the null results of direct detection experiments, since the derivative couplings of Goldstone bosons suppress dark matter--nucleon scattering at low momentum transfer. 
We generalize the commonly studied U(1)-symmetric setup to a hidden sector with a global O($N$) symmetry, coupled to the Standard Model via the Higgs portal and spontaneously broken to O($N-1$). 
Small explicit breaking of the symmetry lifts the degeneracy of the resulting multiplet of pseudo-Goldstone bosons, the lightest of which is the dark matter candidate. 
Using O(3), with two pseudo-Goldstone states, as a benchmark, 
we carry out the standard analysis highlighting the essential features differing from the U(1) case: first, in the computation of the relic density coannihilations need to be taken into account and second, for very small mass splittings within the Goldstone multiplet inelastic scattering into the heavier state can contribute to the nuclear recoil rate in direct detection. 
We confront the benchmark model with constraints from relic density, colliders and direct and indirect detection results.
\end{abstract}

\preprint{HIP-2026-31/TH}
\maketitle

%
\section{Introduction}
\label{sec:intro}

Dark matter (DM) accounts for about 84\% of the matter density of the Universe~\cite{Planck:2018vyg}. Particle DM with weak-scale masses and couplings remains an appealing paradigm: its abundance can be produced by thermal freeze-out in the early Universe, and the same interactions make it accessible to direct, indirect and collider searches today.

Despite decades of experimental effort, direct detection experiments have not observed DM scattering off nuclei, and the resulting limits now reach $\sigma_{\rm SI}\sim 10^{-48}\ {\rm cm}^2$~\cite{LZ:2024zvo}. Pseudo-Goldstone DM is a class of models that decouples the dynamics responsible for the relic abundance from the DM--nucleon scattering rate today~\cite{Azevedo:2018oxv,Balkin:2018tma,Azevedo:2018exj,Alanne:2018zjm,Gross:2017dan,Karamitros:2019ewv}. Since Goldstone bosons couple derivatively, their scattering amplitudes are suppressed by the small momentum transfer in direct detection, while annihilation in the early Universe proceeds at $s\simeq 4m_{\rm DM}^2$ and remains unsuppressed.

Most studies of pseudo-Goldstone DM consider a complex scalar with an approximate U(1) symmetry, which contains a single pseudo-Goldstone state. In this paper we extend this framework to a hidden sector with a global O($N$) symmetry, coupled to the Standard Model (SM) via the Higgs portal. The symmetry is spontaneously broken to O($N-1$), giving rise to a multiplet of $N-1$ Goldstone bosons. Small explicit breaking gives these states masses and lifts their degeneracy, so that the lightest one is the DM candidate. Its stability is guaranteed by a residual $\mathbb{Z}_2$ symmetry under which all pseudo-Goldstone fields are odd.

As a benchmark we study the minimal case $N=3$, with two pseudo-Goldstone states. Compared with the U(1) case, the extended spectrum implies new features. 
First, coannihilations of the two pseudo-Goldstone states need to be taken into account. 
Through $s$-channel scalar exchange these may lead to additional resonances in the effective annihilation cross section. 
These would be kinematically shifted with respect to the usual resonance at $m_{\rm DM}\simeq M/2$, where $M$ is the mediator mass, and appear as additional dips in the value of the portal coupling required for the observed relic abundance. 
However, as we demonstrate, these are suppressed when the relic density is evaluated using the proper thermal averaging.
Second, in direct detection the DM can scatter inelastically into the heavier state. 
However, this requires a very small splitting, $\delta/m_{\rm DM}\lesssim\mathcal{O}(10^{-6})$, to be accessible.

The paper is organized as follows. In Sec.~\ref{sec:model} we introduce the O($N$) model, the explicit symmetry breaking and the O(3) benchmark. In Sec.~\ref{sec:pheno} we study the phenomenology of the benchmark model, namely collider constraints, the relic abundance, and direct and indirect detection. We conclude in Sec.~\ref{sec:checkout}. The couplings and matrix elements are collected in Appendix~\ref{app:xsec}.

\section{The model}
\label{sec:model}

\subsection{O($N$)-symmetric hidden sector}
\label{sec:ON}

We extend the SM by a hidden sector consisting of a real scalar multiplet $\Phi=(\sigma,{\boldsymbol{\pi}})^T$ in the fundamental representation of a global O($N$) symmetry, with $N\geq 3$. Its Lagrangian is
\be
{\cal L}_\Phi=\partial_\mu\Phi^T\partial^\mu\Phi-\mu_\Phi^2\Phi^T\Phi-\lambda_\Phi\left(\Phi^T\Phi\right)^2.
\ee
The hidden-sector fields are SM singlets and can therefore couple to the SM only through gauge-invariant singlet operators. At the renormalizable level, the only such interaction is the Higgs portal,
\be
{\cal L}_{\rm{P}}=-\lambda_{H\Phi}(H^\dagger H)(\Phi^T\Phi).
\ee
The O($N$)-symmetric Lagrangian is then ${\cal L}={\cal L}_{\rm{SM}}+{\cal L}_\Phi+{\cal L}_{\rm{P}}$, with the scalar potential
\be
V_{\rm{S}}(H,\Phi)=\mu_H^2(H^\dagger H)+\lambda_H\left(H^\dagger H\right)^2+\mu_{\Phi}^2\Phi^T\Phi+\lambda_\Phi\left(\Phi^T\Phi\right)^2+\lambda_{H\Phi}(H^\dagger H)(\Phi^T\Phi).
\label{eq:VS}
\ee

Depending on the parameters, the potential~\eqref{eq:VS} admits several vacuum structures. We consider the phase in which both $H$ and $\Phi$ acquire vacuum expectation values, and parametrize the fields around the vacuum as
\be
H=\frac{1}{\sqrt{2}}\begin{pmatrix}
    h^+ \\ v+h
\end{pmatrix},\qquad \Phi=\frac{1}{\sqrt{2}}(w+\sigma,{\boldsymbol{\pi}}).
\ee
The would-be Goldstone bosons of the Higgs doublet become the longitudinal components of the massive electroweak gauge bosons. The vacuum expectation value $w$ breaks O($N$) spontaneously to O($N-1$), and the $N-1$ components of ${\boldsymbol{\pi}}$ are Goldstone bosons which remain in the physical spectrum.

The minimization conditions of the potential are
\begin{align}
    \mu_H^2 &= -v^2\lambda_H-\frac{1}{2}w^2\lambda_{H\Phi},\notag\\
    \mu_\Phi^2 &= -w^2\lambda_\Phi-\frac{1}{2}v^2\lambda_{H\Phi}.
\end{align}

The scalar $\sigma$ mixes with the neutral component $h$ of the Higgs doublet. The mass eigenstates are
\begin{equation}
    \begin{pmatrix} H_1 \\ H_2 \end{pmatrix}
    =\begin{pmatrix} \cos\alpha & -\sin\alpha \\ \sin\alpha & \cos\alpha \end{pmatrix}\begin{pmatrix} h \\ \sigma \end{pmatrix},
    \qquad
    \tan(2\alpha)=-\frac{vw\lambda_{H\Phi}}{v^2\lambda_H-w^2\lambda_\Phi},
    \label{eq:scalarrot}
\end{equation}
where $H_1$ is identified with the observed Higgs boson, $m_{H_1}=125$~GeV, and $H_2$ is a new scalar. With $m_{H_1}$ and the electroweak scale $v=246$~GeV fixed, the O($N$)-symmetric potential has three free parameters, which we take to be the mass $m_{H_2}$, the mixing angle $\alpha$ and the portal coupling $\lambda_{H\Phi}$. The remaining Lagrangian parameters are then given by
\begin{align}
    \lambda_\Phi &= \frac{1}{w^2}\left(v^2\lambda_H+vw\lambda_{H\Phi}\cot(2\alpha)\right),\notag \\
    \lambda_H &=\frac{1}{2v^2}\left(m_{H_2}^2+m_{H_1}^2\cot^2\alpha\right)\sin^2\alpha, \notag \\
    w &= -\frac{1}{v\lambda_{H\Phi}}\left(m_{H_1}^2-m_{H_2}^2\right)\cos\alpha\sin\alpha.
    \label{eq:params}
\end{align}

\subsection{Explicit symmetry breaking}
\label{sec:SB}

To obtain a viable DM candidate, the Goldstone bosons must acquire masses. We therefore assume that the O($N$) symmetry is only approximate, so that the components of ${\boldsymbol{\pi}}$ are pseudo-Goldstone bosons. In addition, we assume explicit symmetry breaking which lifts the degeneracy within the pseudo-Goldstone multiplet. To this end we introduce the symmetry-breaking potential
\be
V_{\rm{SB}}(H,\Phi)=\frac{1}{2}\mu_1^2\pi_1^2+\frac{1}{2}\mu_2^2\sum_{i=2}^{N-1}\pi_i^2+\lambda_1\pi_1\sum_{i=2}^{N-1}\pi_i\left(H^\dagger H+(w+\sigma)^2\right).
\label{eq:vsb}
\ee

Several comments on the form of this potential are in order.
First, the explicit quadratic terms define the mass patterns of the pseudo-Goldstone multiplet. While other textures are possible, we consider the simplest one: a single light state, $\pi_1$, and $N-2$ heavier, degenerate states $\pi_2,\dots,\pi_{N-1}$.
Second, the dimension-four term mixes $\pi_1$ with the heavier states. In general one could introduce independent couplings $\lambda_{1i}$, but to illustrate the effects within a simple setup we set them all equal, $\lambda_{1i}\equiv\lambda_1$.
Third, $V_{\rm SB}$ is invariant under ${\boldsymbol{\pi}}\to-{\boldsymbol{\pi}}$, as is the rest of the Lagrangian. This $\mathbb{Z}_2$ symmetry guarantees the stability of the lightest pseudo-Goldstone state.

The soft breaking terms, $\mu_i^2$, alone preserve the derivative nature of the pseudo-Goldstone couplings at tree level. At loop level they generate a contribution to the DM--nucleon scattering amplitude that does not vanish at zero momentum transfer~\cite{Azevedo:2018oxv,Azevedo:2018exj,Alanne:2020jwx}. If only soft breaking is present, these one-loop effects dominate the direct detection cross section~\cite{Alanne:2018zjm}. The dimension-four coupling $\lambda_1$, on the other hand, contributes already to the tree-level cross section. We use it as a quantitative proxy for the radiative symmetry-breaking effects.

Depending on the ultraviolet completion, several other symmetry-breaking operators could be present. Our aim is to illustrate the generic consequences of the explicit breaking, and for this purpose a single coupling of the phenomenological form described above is sufficient.

\subsection{The O(3) benchmark}
\label{sec:benchmark}

In the remainder of this paper we fix $N=3$, the minimal case with two pseudo-Goldstone states, $\pi_1$ and $\pi_2$. The coupling $\lambda_1$ mixes these states, and the mass eigenstates are
\begin{equation}
    \begin{pmatrix}\eta_1 \\ \eta_2 \end{pmatrix} =
    \begin{pmatrix} \cos\beta & -\sin\beta \\ \sin\beta & \cos\beta \end{pmatrix}\begin{pmatrix} \pi_1 \\ \pi_2 \end{pmatrix},
    \qquad
    \tan(2\beta)=-\frac{2(v^2/2+w^2)\lambda_1}{\mu_1^2-\mu_2^2},
\end{equation}
with masses $m_1\equiv m_{\eta_1}$ and $m_2\equiv m_{\eta_2}$. We consider the region of parameter space where $m_1<m_2$, so that $\eta_1$ is the DM candidate, and denote the mass splitting by $\delta\equiv m_2-m_1$. The symmetry-breaking potential has three free parameters, which we trade for $\beta$, $m_1$ and $m_2$. The coupling $\lambda_1$ follows from the expression for $\tan(2\beta)$, and diagonalization of the mass matrix gives
\begin{align}
\mu_1^2 &= \frac{1}{2}\left[m_1^2+m_2^2+(m_1^2-m_2^2)\cos(2\beta)\right], \notag \\
\mu_2^2 &= \frac{1}{2}\left[m_1^2+m_2^2-(m_1^2-m_2^2)\cos(2\beta)\right].
\end{align}

In total, the benchmark model has eight parameters, two of which are fixed by the Higgs mass and the electroweak scale. We take the six free parameters to be
\be
m_{H_2},\quad m_1,\quad m_2,\quad \alpha,\quad \beta,\quad \lambda_{H\Phi}.
\ee
The couplings of the physical states follow by expressing the Lagrangian in terms of $H_{1,2}$ and $\eta_{1,2}$, and are given in Appendix~\ref{app:xsec}. Unless stated otherwise, we use the parameter values 
$m_{H_2}=500$ GeV, $\alpha=0.1$, $\beta=0.1$, $m_2=1.1 m_1$, and present our results in the $(m_1,\lambda_{H\Phi})$ plane.

\section{Phenomenology of the benchmark model}
\label{sec:pheno}

We now confront the O(3) benchmark with collider constraints, the observed relic abundance, and the limits from direct and indirect detection. Where the formalism applies to general $N$ with only trivial changes, we keep $N$ general.

\subsection{Collider constraints}
\label{sec:collider}

The couplings of the SM-like Higgs boson $H_1$ to SM particles are scaled by $\cos\alpha$ with respect to those of the SM Higgs boson. Each production and decay channel of $H_1$ is characterized by the signal strength
\be
\mu_{iX}=\frac{\sigma(i\rightarrow H_1)}{\sigma(i\rightarrow H_{\rm{SM}})}\cdot \frac{{\rm{Br}}(H_1\rightarrow X)}{{\rm{Br}}(H_{\rm{SM}}\rightarrow X)},
\ee
where $i$ denotes the partonic initial state in a $pp$ collision and $X$ the final state. In the present model the signal strength is mainly affected by the rescaling of the production cross sections by $\cos^2\alpha$. The global signal strength is measured to be $\mu = 1.002 \pm 0.057$ by CMS~\cite{CMS:2022dwd} and $\mu = 1.05 \pm 0.06$ by ATLAS~\cite{ATLAS:2022vkf}. Treating these measurements as independent yields the naive combination $\mu = 1.025\pm0.041$, and we interpret the resulting $2\sigma$ lower limit as a conservative estimate $\cos^2\alpha > 0.94$.

The total width of the Higgs boson is measured to be $\Gamma_{H_1}^{\rm{tot}}=3.0^{+2.0}_{-1.5}$~MeV by CMS~\cite{CMS:2024eka} and $\Gamma_{H_1}^{\rm{tot}}=4.3^{+2.7}_{-1.9}$~MeV by ATLAS~\cite{ATLAS:2024jry}, compatible with the SM prediction of 4.1~MeV. In our model, new decay channels of $H_1$ open up if kinematically allowed: $H_1\rightarrow\eta_i\eta_j$ and $H_1\rightarrow H_2H_2$. We assume that $\eta_2$ is long-lived on collider scales, so that all $\eta_i$ escape the detector, while $H_2$ decays promptly unless $\alpha$ is extremely small. Denoting
\be
\Gamma_{\rm inv}=\sum_{i\leq j}\Gamma(H_1\rightarrow \eta_i\eta_j),\qquad
\Gamma'=\Gamma(H_1\rightarrow H_2H_2),
\ee
the invisible branching ratio of the SM-like Higgs boson is
\be
{\rm{Br}}_{\rm{inv}}=\frac{\Gamma_{\rm inv}}{\cos^2\alpha\,\Gamma_{\rm{SM}}+\Gamma_{\rm inv}+\Gamma'},
\ee
where the factor $\cos^2\alpha$ accounts for the rescaled couplings of $H_1$ to SM particles. The partial widths are given by
\be
\Gamma(H_1\rightarrow X_iX_j)=\frac{1}{1+\delta_{ij}}\frac{V_{X_iX_j H_1}^2}{16\pi m_{H_1}}
\sqrt{\lambda(1,\frac{m_{X_i}^2}{m_{H_1}^2},\frac{m_{X_j}^2}{m_{H_1}^2})},
\ee
where $\lambda(x,y,z)=x^2+y^2+z^2-2xy-2xz-2yz$ is the  K\"all\'en function, vertex factors $V_{X_iX_jH_1}$ are given in App.~\ref{app:xsec} and the prefactor with $\delta_{ij}$ provides the symmetry factor for the phase space in the case of identical final state particles.
The current experimental limits are ${\rm{Br}}(H_1\rightarrow{\rm{inv.}})<0.13$ from ATLAS~\cite{ATLAS:2022vkf} and $<0.16$ from CMS~\cite{CMS:2022dwd} at 95\% CL. We use the more conservative value 0.16 in our numerical analysis.

\subsection{Relic abundance}
\label{sec:relic}

The Planck observations~\cite{Planck:2018vyg} determine the DM abundance to be
\be
\Omega_{\rm{DM}} h^2=0.120\pm 0.001,
\ee
where $h$ is the reduced Hubble parameter. We assume that $\eta_1$ constitutes all of the DM.

Since the pseudo-Goldstone states share the stabilizing $\mathbb{Z}_2$ symmetry and are nearly degenerate, coannihilations must be taken into account~\cite{Griest:1990kh}. Order the masses as $m_1<m_2\leq\cdots\leq m_{N-1}$. The relevant processes are annihilations $\eta_i\eta_j\to X$, where $X$ is any kinematically allowed final state that is even under the $\mathbb{Z}_2$. In principle, the abundance of each state must be tracked separately. 
If the conversions $\eta_i\leftrightarrow \eta_1$ are rapid compared with the Hubble rate, 
the evolution reduces to a single equation for the total number density $n=\sum_i n_i$,
\be
\frac{dn}{dt}+3Hn=-\langle \sigma_{\rm{eff}}v\rangle\left(n^2-n_{\rm{eq}}^2\right),
\label{eq:Boltzmann}
\ee
with $H$ the Hubble rate. Assuming that all $\eta_i$ are nonrelativistic, the effective cross section is
\be
\sigma_{\rm{eff}}=\sum_{i,j=1}^{N-1}\sigma_{ij}\frac{g_ig_j}{g_{\rm{eff}}^2}(1+\Delta_i)^{3/2}(1+\Delta_j)^{3/2}e^{-x(\Delta_i+\Delta_j)},
\qquad
g_{\rm{eff}}=\sum_{i=1}^{N-1} g_i(1+\Delta_i)^{3/2}e^{-x\Delta_i},
\ee
where $\sigma_{ij}$ is the cross section for $\eta_i\eta_j\to X$, $x=m_1/T$, $\Delta_i=(m_i-m_1)/m_1$, and $g_i$ counts the internal degrees of freedom of $\eta_i$.
We note that conversions are fast except near the $H_1$-pole, where the coupling $\lambda_{H\Phi}$ is small and the rates, which scale like $\lambda_{H\Phi}^2$, drop below the Hubble factor, so there the coupled Boltzmann equations would be needed for more precise analysis.

Since Eq.~\eqref{eq:Boltzmann} has the same form as the Boltzmann equation for a single WIMP, the relic abundance can be computed with the standard methods, see e.g.~\cite{Kolb:1990vq}. The cross sections $\sigma_{ij}$ are given in Appendix~\ref{app:xsec}.

\begin{figure}[tb]
\includegraphics[width=.45\textwidth]{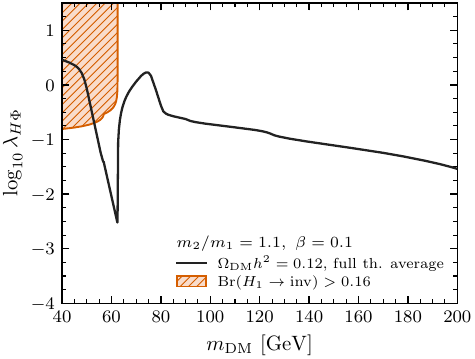} 
\includegraphics[width=.45\textwidth]{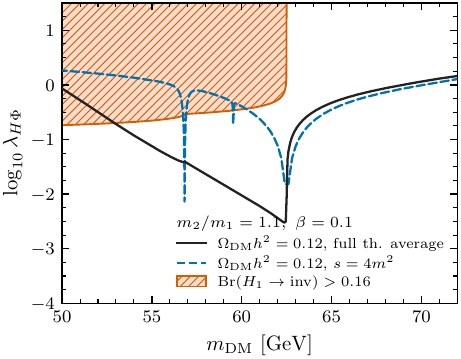}
\caption{Contours of the observed relic abundance, $\Omega_{\rm DM}h^2=0.120$, in the $(m_1,\log_{10}\lambda_{H\Phi})$ plane, with $m_1$ in GeV. The right panel zooms into the resonance region.
The solid line corresponds to the computation with the thermal average and the dashed blue line in the right panel is the 
threshold approximation computation.}
\label{fig:relicdensity}
\end{figure}

The resulting contours of the observed relic abundance in the $(m_1,\lambda_{H\Phi})$ plane computed using the full thermal average cross section 
are shown in Fig.~\ref{fig:relicdensity}. For $m_1$ below the $WW$ threshold, annihilation proceeds dominantly via $s$-channel exchange of $H_1$ and $H_2$. As in the U(1) case, the annihilation $\eta_1\eta_1\to H_k^*$ is resonantly enhanced at $m_1\simeq m_{H_k}/2$.

In the threshold approximation, where each $\sigma_{ij}v$ is evaluated at
$\sqrt{s}=m_i+m_j$, the multiplet structure appears to produce additional
resonances at $m_1\simeq m_{H_k}/(2r)$ ($\eta_2\eta_2$) and
$m_1\simeq m_{H_k}/(1+r)$ ($\eta_1\eta_2$), with $r=m_2/m_1$ and 
as illustrated in the right panel of Figure~\ref{fig:relicdensity}. 
These features are an artefact of the approximation and disappear in the full thermal
average~\cite{Griest:1990kh}. In the threshold approximation the heavier state
contributes the energy $2\delta$ needed to reach the pole as rest mass,
weighted by $e^{-2\delta/T}$, while the light pairs are restricted to
$\sqrt{s}=2m_1$. In the thermal bath, however, $\eta_1$ pairs reach
$\sqrt{s}=m_{H_k}$ with the same Boltzmann cost. 
For a narrow resonance the resonant part of the thermal average is
\be
n_{\rm eq}^2\langle\sigma_{\rm eff}v\rangle\big|_{\rm res}\simeq
\frac{T\,K_1(m_{H_k}/T)}{32\pi^3 m_{H_k}}\,{\rm Br}(H_k\to{\rm SM})
\sum_{i,j}g_ig_j\,|V_{\eta_i\eta_jH_k}|^2\,
\lambda^{1/2}(m_{H_k}^2,m_i^2,m_j^2),
\label{eq:NWA}
\ee
so all channels share the same Boltzmann factor and differ only by their
couplings and phase space. Since $|V_{\eta_2\eta_2H_k}|\simeq|V_{\eta_1\eta_1H_k}|$
and the $\eta_2\eta_2$ phase space is smaller, the heavier states only enhance
the thermally broadened $\eta_1\eta_1$ resonance, by at most a factor of order
two, and turn on smoothly below $m_1=m_{H_k}/(2r)$ and $m_{H_k}/(1+r)$. The
relic-density contour therefore shows a single, broadened funnel below
$m_1=m_{H_k}/2$ rather than separate dips.

\subsection{Direct detection}
\label{sec:DD}

\paragraph{Elastic scattering.}
Direct detection experiments search for nuclear recoils induced by DM scattering. For DM masses $m_{\rm DM}\gtrsim 10$~GeV, the leading constraints come from the LZ experiment~\cite{LZ:2024zvo}, which excludes spin-independent DM--nucleon cross sections down to $\sigma_{\rm SI}\approx 2.2\times 10^{-48}\ {\rm cm}^2$ at $m_{\rm DM}\approx 40$~GeV. These limits assume elastic scattering and the Standard Halo Model (SHM) for the DM velocity distribution.

The SHM velocity distribution in the detector frame is a truncated Maxwell--Boltzmann distribution, boosted by the velocity of the Earth with respect to the Galactic rest frame,
\be
f_{\rm{DM}}({\bf{v}})=\frac{1}{{\cal N}}e^{-({\bf{v}}+{\bf{v}}_\oplus)^2/v_0^2}\Theta(v_{\rm{esc}}-|{\bf{v}}+{\bf{v}}_\oplus|),
\label{eq:fSHM}
\ee
where ${\cal N}$ is a normalization factor, $v_0=220$~km/s, and $v_{\rm{esc}}=544$~km/s~\cite{Evans:2018bqy}. The lab velocity is denoted by ${\bf{v}}_\oplus$.

For spin-independent interactions without additional velocity dependence, the event rate depends on the velocity distribution only through the integral
\be
g(v_{\rm{min}})=\int d^3v\,\frac{1}{v}f_{\rm{DM}}({\bf{v}})\Theta(v-v_{\rm{min}}),
\ee
where $v_{\rm{min}}$ is the minimum DM velocity required to produce a nuclear recoil energy $E_{\rm R}$. For the SHM this integral can be evaluated analytically~\cite{DelNobile:2021wmp}. The differential rate of elastic DM--nucleus scattering is~\cite{Cirelli:2024ssz}
\begin{equation}
    \frac{dR}{dE_{\rm R}} = \frac{\rho_{\rm DM}\sigma_{\rm SI}A^2F^2(q^2)}{2m_{\rm DM}\mu_n^2}g(v_{\rm min}),
    \label{eq:dRdE}
\end{equation}
where $\rho_{\rm DM} = 0.3\ {\rm GeV}/{\rm cm}^3$ is the local DM density, $\mu_n$ is the DM--nucleon reduced mass, $A$ is the mass number of the target nucleus and $F(q^2)$ is the nuclear form factor, for which we use the Helm form.
For elastic scattering,
\be
v_{\rm{min}}=\sqrt{\frac{m_NE_{\rm R}}{2\mu_N^2}},
\ee
where $m_N$ is the mass of the target nucleus, and $\mu_N$ is the DM-nucleus reduced mass.

In our model, the spin-independent DM--nucleon cross section in the nonrelativistic limit is
\begin{equation}
    \frac{d\sigma_{\rm SI}}{d\Omega}=\frac{|{\cal M}|^2}{64\pi^2 s}=\frac{\lambda_{\rm{eff}}^2f_n^2 m_n^2\mu_n^2}{16\pi^2 m_{\rm{DM}}^2},
    \label{eq:sigmaSI}
\end{equation}
where $m_n$ is the nucleon mass, $\mu_n$ the DM--nucleon reduced mass, $f_n\simeq 0.3$ the Higgs--nucleon coupling, and
\be
\lambda_{\rm{eff}}^2\equiv\frac{1}{4f_n^2m_n^4}|{\cal M}|^2=\frac{1}{4m_n^2 v^2}\left(\frac{V_{\eta_1\eta_1 H_1}\cos\alpha}{t-m_{H_1}^2}+\frac{V_{\eta_1\eta_1 H_2}\sin\alpha}{t-m_{H_2}^2}\right)^2(4m_n^2-t).
\label{eq:lambdaeff}
\ee
In the limit of purely soft breaking, the two terms in Eq.~\eqref{eq:lambdaeff} cancel at $t\to 0$, reflecting the derivative nature of the Goldstone couplings. The coupling $\lambda_1$ spoils this cancellation and yields an unsuppressed contribution.

\paragraph{Inelastic scattering.}
Since the DM is the lightest member of a multiplet, the transition $\eta_1N\to\eta_2N$, mediated by the off-diagonal couplings $V_{\eta_1\eta_2H_k}$, can in principle contribute to the nuclear 9recoil rate. For inelastic scattering the minimum velocity becomes~\cite{Barello:2014uda}
\be
v_{\rm min}=\frac{1}{\sqrt{2m_NE_{\rm R}}}\left(\frac{m_NE_{\rm R}}{\mu}+\delta\right),
\ee
with $\delta=m_2-m_1$, so the channel is open only for $\delta<\mu v_{\rm max}^2/2$, where the maximal DM velocity in the detector frame is 
$v_{\rm max}=v_{\rm esc}+v_\oplus$. 
For a xenon target this gives $\delta\lesssim {\cal O}(100~\text{keV})$ 
at $m_1\sim{\cal O}(100~\text{GeV})$,
i.e.\ $\delta/m_1\lesssim\mathcal{O}(10^{-6})$, and the experimental recoil threshold reduces the accessible range further. For the splittings considered in this work, $\delta/m_1=\mathcal{O}(0.1)$, the inelastic channel is therefore closed by many orders of magnitude, and the direct detection constraints follow from elastic scattering alone.

Moreover, in the model defined by Eq.~\eqref{eq:vsb} the inelastic channel does not become relevant even when it is kinematically open. 
This is because the coupling $\lambda_1$ both mixes $\pi_1$ with $\pi_2$ and couples them to $h$ and $\sigma$. 
Defining $\mathcal{O}\equiv H^\dagger H+(w+\sigma)^2$, writing the hard breaking term as $\lambda_1\pi_1\pi_2\,\mathcal{O}$ and rotating $\pi_{1,2}$ to $\eta_{1,2}$ gives the 
relevant interaction term of the form
\be
\lambda_1\pi_1\pi_2\,\delta\mathcal{O}=\lambda_1\left[-\tfrac12\sin2\beta\,(\eta_1^2-\eta_2^2)+\cos2\beta\,\eta_1\eta_2\right]\delta\mathcal{O},
\qquad \delta\mathcal{O}=v\,h+2w\,\sigma+\dots
\label{eq:rotSB}
\ee
Since the O(3)-symmetric couplings contribute to the scattering amplitudes only at $\mathcal{O}(t)$, both the elastic and inelastic amplitudes at $t\to0$ arise from Eq.~\eqref{eq:rotSB}, and their ratio
is
\be
\left|A_{11}/A_{12}\right|_{t\to0}=|\tan2\beta|.
\label{eq:ratioA}
\ee
In the minimal potential the mixing angle is fixed by $\lambda_1$ itself, $\tan2\beta=-2\lambda_1\langle\mathcal{O}\rangle/(\mu_1^2-\mu_2^2)$. A splitting small enough to open the inelastic channel thus implies $|\mu_1^2-\mu_2^2|\ll\lambda_1\langle\mathcal{O}\rangle$, i.e.\ $\beta\to\pi/4$, and the hard breaking couples the mass eigenstates only diagonally. Equivalently, the off-diagonal couplings of App.~\ref{app:xsec} satisfy $V_{\eta_1\eta_2H_k}\propto(m_2^2-m_1^2)\sin4\beta$ and vanish as $\delta\to0$. In the minimal model elastic scattering therefore dominates throughout the parameter space.

\paragraph{Extending the model.}
The LZ experiment has recently reported a single nuclear recoil event at $2.6\sigma$ in an extended recoil-energy window, which, if interpreted as DM scattering, points to $m_{\rm DM}\gtrsim200$~GeV~\cite{LZ:2026axp}. The absence of accompanying events at lower recoil energies disfavours the simplest elastic interpretation, while inelastic scattering, whose kinematic threshold removes the low-energy part of the spectrum~\cite{Tucker-Smith:2001myb}, is one of the possibilities put forward. 
We will now outline how the framework we have considered in this work can accommodate an inelastic-dominated signal, 
at the price of an additional parameter and a strong tuning. 

The relation between mixing and coupling can be removed by a soft off-diagonal mass term, 
\be 
V_{\rm SB}\to V_{\rm SB}+\mu_{12}^2\,\pi_1\sum_{i\geq2}\pi_i.
\ee 
Using the definitions from Eq.~\eqref{eq:rotSB}, for $N=3$ the off-diagonal entry of the mass matrix becomes $\epsilon\equiv\mu_{12}^2+\lambda_1\langle\mathcal{O}\rangle$, while the coupling to $\delta\mathcal{O}$ remains $\lambda_1$. Consequently, 
the mixing and the inelastic coupling can be varied independently. 
From Eq.~\eqref{eq:ratioA}, the inelastic channel dominates provided
\be
\left|A_{11}/A_{12}\right|_{t\to0}\simeq\frac{2|\epsilon|}{\Delta m^2}\ll1,\qquad \Delta m^2\equiv m_2^2-m_1^2\simeq2m_1\delta .
\label{eq:elinelratio}
\ee
In this limit, the coupling $V_{\eta_1\eta_2H_k}=\lambda_1(vR_{hk}+2wR_{\sigma k})$,
independently of $\delta$, where $R_{ij}$ are the elements of the rotation matrix defined in Eq.~\eqref{eq:invrotation}

Neglecting kinematic factors, the inelastic DM--nucleon cross section is
\be
\sigma_n^{\rm inel}=\frac{\lambda_1^2F(w)^2f_n^2m_n^2\mu_n^2}{4\pi v^2m_{\rm DM}^2},\qquad
F(w)=v\left(\frac{\cos^2\alpha}{m_{H_1}^2}+\frac{\sin^2\alpha}{m_{H_2}^2}\right)-w\sin(2\alpha)\left(\frac{1}{m_{H_1}^2}-\frac{1}{m_{H_2}^2}\right).
\ee
Using this, we can try to see if the model can describe the event reported by the LZ collaboration.
We take $m_{\rm{DM}}\simeq 200$ GeV and $\delta\sim 100\dots 200$ keV, for which the event rate reported in Ref.~\cite{LZ:2026axp} corresponds to $\sigma_n^{\rm{inel}}\sim 10^{-45}\dots 10^{-43}$ cm$^2$. 
Using $F\simeq v/m_{H_1}^2$ this would require 
$\lambda_1\gtrsim{\cal{O}}(0.1)$. At the same time, the elastic cross section must remain below the limit $\sigma_{\rm{SI}}\lesssim 10^{-47}$ cm$^2$. This, from Eq.~\eqref{eq:elinelratio} requires $|\epsilon|\lesssim 10^{-3}$ GeV$^{2}$. Each of the two terms in $\epsilon$ are of the order $\lambda_1v^2/2\sim 10^3\,{\rm GeV}^2$, requiring 
cancellation at the level of $10^{-6}$ or more. 
This is unprotected by any symmetry and
destabilized by radiative corrections.

A quantitative assessment of this scenario requires, in addition to the recoil spectrum and the rate in the LZ exposure, the cosmology of the nearly degenerate excited state. 
For $\delta\lesssim2m_e$ the $\eta_2$ can decay only via $\eta_2\to\eta_1\gamma\gamma$ through off-shell $H_k$, and may survive with an abundance comparable to that of $\eta_1$, which would open exothermic down-scattering $\eta_2N\to\eta_1N$~\cite{Graham:2010ca}. 
We leave investigation of these model building details for future work.

\begin{figure}[tb]
\includegraphics[width=.45\textwidth]{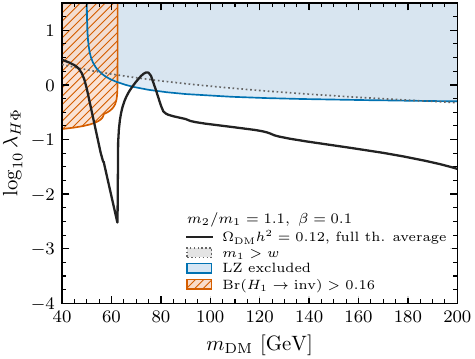}
\includegraphics[width=.45\textwidth]{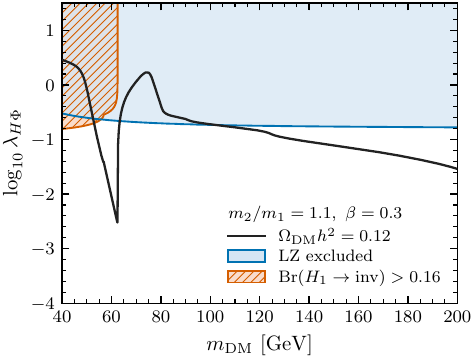}
\caption{Direct detection constraint in the $(m_1,\log_{10}\lambda_{H\Phi})$ plane for $m_2=1.1\,m_1$, for which the elastic approximation is valid. The solid line shows the observed relic abundance. The blue solid shaded regions are excluded by LZ~\cite{LZ:2024zvo} and the orange hatched region by the Higgs invisible width. Above the gray dotted line $m_{\rm{DM}}\ge w$. Left panel corresponds to $\beta=0.1$ and the right panel shows how the direct detection constraint moves as $\beta=0.3$.}
\label{fig:DDlimit}
\end{figure}

To summarize, in the minimal model we have introduced and considered in detail, we implement the direct detection constraint via the usual formulas for elastic scattering. The resulting constraint on the portal coupling $\lambda_{H\Phi}$ as a function of the DM mass is shown in Fig.~\ref{fig:DDlimit} for $m_2=1.1\,m_1$, where the elastic approximation is valid. The shaded region delineated by the solid blue line is excluded at 90\% CL by LZ~\cite{LZ:2024zvo}, and the solid black line shows the contour of the observed relic abundance.

\subsection{Indirect detection}
\label{sec:ID}

Indirect detection searches for the products of DM annihilation or decay in the halo of the Milky Way and in other astrophysical structures. In the WIMP mass range, the leading constraints come from Fermi-LAT observations of Milky Way dwarf spheroidal galaxies~\cite{McDaniel:2023bju}. For pseudo-Goldstone DM, indirect detection can be more constraining than direct detection, since the annihilation cross section is not suppressed, while the scattering cross section is suppressed by the small momentum transfer.

\begin{figure}[tb]
\includegraphics[width=.6\textwidth]{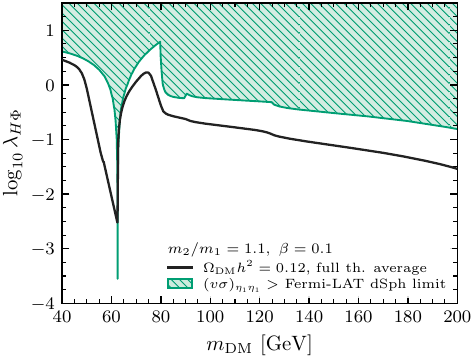}
\caption{Indirect detection constraint in the $(m_1,\log_{10}\lambda_{H\Phi})$ plane for $m_2=1.1\,m_1$
and $\beta=0.1$. 
The solid line shows the observed relic abundance. The green hatched regions are excluded by Fermi-LAT observations  \cite{Boddy:2018qur}.}
\label{fig:InDDlimit}
\end{figure}

We follow the approach of Ref.~\cite{Alanne:2020jwx} and compute the total annihilation cross section into all kinematically accessible two-body SM final states,
\begin{equation}
(\sigma v)_{\rm tot} = \sum_X (\sigma v)_{\eta_1\eta_1 \rightarrow X},\qquad X=
f\bar f, \ WW,\ ZZ,\ H_1H_1, \ H_1H_2,\ H_2H_2.
\end{equation}
The cross section is evaluated in the threshold limit, at $v\sim 10^{-3}$. 
We compare this cross section with the limit of Ref.~\cite{Boddy:2019qak} for the $WW$ final state, or with the $b\bar b$ limit if $m_1<m_W$. This approximation assumes that the gamma-ray spectra from all electroweak-scale final states are similar, so that the limit for the actual mixture of final states does not differ significantly from the $WW$ limit. For example, the invisible decays of the $Z$ boson would lead to a somewhat weaker limit for the $ZZ$ final state, and hence our approach is conservative. The resulting constraint is shown in Fig.~\ref{fig:InDDlimit} together with the contour of the observed relic abundance. We find that the model is not constrained by indirect detection except in a negligibly narrow window at the Higgs resonance.

\section{Conclusions and outlook}
\label{sec:checkout}

We have considered DM arising from a hidden sector with a global O($N$) symmetry, coupled to the SM via the Higgs portal. The spontaneous breaking O($N$)$\to$O($N-1$) yields a multiplet of $N-1$ Goldstone bosons, which become pseudo-Goldstone bosons, light compared with the symmetry-breaking scale, in the presence of small explicit breaking. The explicit breaking also lifts the degeneracy within the multiplet, and the lightest state, stabilized by a residual $\mathbb{Z}_2$ symmetry, is the DM candidate. We presented a quantitative analysis of the benchmark case $N=3$, including constraints from colliders, the relic abundance, and direct and indirect detection.

As in the U(1) case, the tree-level DM--nucleon scattering amplitude is suppressed by the derivative couplings of the Goldstone bosons. This suppression is lifted by the symmetry-breaking couplings, but the resulting cross section can still evade the current experimental limits. 

The extended pseudo-Goldstone spectrum requires the coannihilation formalism for the relic abundance. In the threshold approximation the heavier states appear to produce additional resonances, but with the full thermal average these merge into a single, broadened funnel below $m_1\simeq m_{H_k}/2$, enhanced by at most a factor of order two. Inelastic scattering into the heavier state is kinematically accessible only for the relative mass difference of order $\mathcal{O}(10^{-6})$ or less, and in the minimal model the elastic channel dominates even then. We outlined how an inelastic-dominated signal, as suggested by the recent LZ event, can be accommodated with an additional soft mass term, at the price of a tuning of $\mathcal{O}(10^{-5})$ that no symmetry protects.

Several extensions of this work are possible: other mass textures within the pseudo-Goldstone multiplet and larger $N$, a systematic treatment of loop-level contributions to direct detection in the presence of both soft and hard breaking, and the dynamics of the O($N$) breaking phase transition in the early Universe.

\begin{acknowledgements}
This work has been supported by the Research Council of Finland (grant\# 371542).
\end{acknowledgements}

\appendix

\section{Couplings and annihilation cross sections}
\label{app:xsec}

We collect here the couplings of the physical states in the O(3) benchmark and the squared matrix elements needed for the annihilation cross sections. All couplings $V$ are Feynman-rule vertex factors: a vertex with fields $a,b,\dots$ is $-iV_{ab\dots}$, i.e.\ ${\cal L}\supset -V_{ab\dots}\,ab\cdots/S$, where $S$ is the symmetry factor of identical fields.

The couplings are most compactly written in terms of the singlet vacuum expectation value $w$ of Eq.~\eqref{eq:params} and the components of $h$ and $\sigma$ along the mass eigenstates,
\begin{align}
&h=\sum_k R_{hk}H_k,\qquad \sigma=\sum_k R_{\sigma k}H_k,\notag\\
&R_{h1}=\cos\alpha,\quad R_{h2}=\sin\alpha,\quad R_{\sigma1}=-\sin\alpha,\quad R_{\sigma2}=\cos\alpha .
\label{eq:invrotation}
\end{align}
In terms of the physical parameters, the Lagrangian couplings are
\begin{align}
\lambda_H&=\frac{m_{H_1}^2\cos^2\alpha+m_{H_2}^2\sin^2\alpha}{2v^2},\qquad
\lambda_\Phi=\frac{m_{H_1}^2\sin^2\alpha+m_{H_2}^2\cos^2\alpha}{2w^2},\notag\\
\lambda_1&=\frac{(m_2^2-m_1^2)\sin2\beta}{v^2+2w^2},
\end{align}
and the hard symmetry breaking acts in the $\eta$ basis through the matrix
\be
X=\begin{pmatrix}-\sin2\beta & \cos2\beta\\ \cos2\beta & \sin2\beta\end{pmatrix}.
\ee
The trilinear and quartic couplings of the pseudo-Goldstone bosons are then
\begin{align}
V_{\eta_i\eta_jH_k}&=\delta_{ij}\,\frac{m_{H_k}^2R_{\sigma k}}{w}+\lambda_1X_{ij}\left(vR_{hk}+2wR_{\sigma k}\right),
\label{eq:V3}\\
V_{\eta_i\eta_jH_kH_l}&=\delta_{ij}\left(\lambda_{H\Phi}R_{hk}R_{hl}+2\lambda_\Phi R_{\sigma k}R_{\sigma l}\right)+\lambda_1X_{ij}\left(R_{hk}R_{hl}+2R_{\sigma k}R_{\sigma l}\right),
\label{eq:V4}
\end{align}
and the scalar self-couplings are
\begin{align}
V_{H_kH_lH_m}={}&6\lambda_Hv\,R_{hk}R_{hl}R_{hm}+6\lambda_\Phi w\,R_{\sigma k}R_{\sigma l}R_{\sigma m}\notag\\
&+\lambda_{H\Phi}v\left(R_{hk}R_{\sigma l}R_{\sigma m}+R_{\sigma k}R_{hl}R_{\sigma m}+R_{\sigma k}R_{\sigma l}R_{hm}\right)\notag\\
&+\lambda_{H\Phi}w\left(R_{hk}R_{hl}R_{\sigma m}+R_{hk}R_{\sigma l}R_{hm}+R_{\sigma k}R_{hl}R_{hm}\right).
\label{eq:VHHH}
\end{align}
The first term in Eq.~\eqref{eq:V3} is the O(3)-symmetric pseudo-Goldstone coupling, proportional to $m_{H_k}^2$, which leads to the cancellation of the DM--nucleon amplitude at $t\to0$. 
The second term is the hard breaking. 
For example,
\begin{align}
V_{\eta_1\eta_1H_1}&=-\frac{m_{H_1}^2\sin\alpha}{w}-\lambda_1\sin2\beta\left(v\cos\alpha-2w\sin\alpha\right),\notag\\
V_{\eta_1\eta_2H_1}&=\lambda_1\cos2\beta\left(v\cos\alpha-2w\sin\alpha\right).
\end{align}
The couplings to the SM states are
\be
V_{H_kWW}=\frac{2m_W^2}{v}R_{hk},\qquad V_{H_kZZ}=\frac{2m_Z^2}{v}R_{hk},\qquad V_{H_kff}=-\frac{m_f}{v}R_{hk}.
\ee

Using the above relations, the squared matrix elements are written compactly as follows:
\begin{align}
|\mathcal{M}|^2_{\eta_i\eta_j\to f\bar f}
&=
2\,N_{cf}\,(s-4m_f^2)
\sum_{k,l}
\frac{
V_{\eta_i\eta_j H_k}\,
V_{H_k ff}\,
V_{\eta_i\eta_j H_l}\,
V_{H_l ff}
}{
\left(
s-m_{H_k}^2-i\,m_{H_k}\Gamma_{H_k}
\right)
\left(
s-m_{H_l}^2+i\,m_{H_l}\Gamma_{H_l}
\right)
},
\qquad i,j=1,2.
\end{align}
\begin{align}
|\mathcal{M}|^2_{\eta_i\eta_j\to WW}
&=
\left(
3+\frac{s(s-4m_W^2)}{4m_W^4}
\right)
\sum_{k,l}
\frac{
V_{\eta_i\eta_j H_k}\,
V_{H_k WW}\,
V_{\eta_i\eta_j H_l}\,
V_{H_l WW}
}{
\left(
s-m_{H_k}^2-i\,m_{H_k}\Gamma_{H_k}
\right)
\left(
s-m_{H_l}^2+i\,m_{H_l}\Gamma_{H_l}
\right)
},
\qquad i,j=1,2.
\end{align}
\begin{align}
|\mathcal{M}|^2_{\eta_i\eta_j\to ZZ}
&=
\left(
3+\frac{s(s-4m_Z^2)}{4m_Z^4}
\right)
\sum_{k,l}
\frac{
V_{\eta_i\eta_j H_k}\,
V_{H_k ZZ}\,
V_{\eta_i\eta_j H_l}\,
V_{H_l ZZ}
}{
\left(
s-m_{H_k}^2-i\,m_{H_k}\Gamma_{H_k}
\right)
\left(
s-m_{H_l}^2+i\,m_{H_l}\Gamma_{H_l}
\right)
},
\qquad i,j=1,2.
\end{align}
\begin{align}
|\mathcal{M}|^2_{\eta_i\eta_j\to H_k H_l}
&=
\Bigg|
V_{\eta_i\eta_j H_k H_l}
+
\sum_{m=1}^{2}
(t_m+u_m)\,
V_{\eta_i\eta_m H_k}\,
V_{\eta_j\eta_m H_l}
\nonumber \\
& +
\frac{
V_{\eta_i\eta_j H_1}\,
V_{H_1 H_k H_l}
}{
s-m_{H_1}^2-i\,m_{H_1}\Gamma_{H_1}
}
+
\frac{
V_{\eta_i\eta_j H_2}\,
V_{H_2 H_k H_l}
}{
s-m_{H_2}^2-i\,m_{H_2}\Gamma_{H_2}
}
\Bigg|^2,
\nonumber\\
&\qquad
i,j=1,2,
\qquad
H_k,H_l=H_1,H_2 .
\end{align}
Above, we have used the shorthand notation $t_m\equiv 1/(t-m_m^2)$, $u_m\equiv 1/(u-m_m^2)$.
The cross section for the process $\eta_i\eta_j\rightarrow AB$ is 
\be 
\sigma_{ij\rightarrow AB}=\frac{1}{16\pi\lambda(s,m_i^2,m_j^2)}
\int_{t_-}^{t_+}dt\,|{\cal M}(ij\rightarrow AB)|^2,
\ee 
where the integration limits are given by 
\be 
t_\pm=m_i^2+m_A^2-\frac{1}{2s}(m_i^2-m_j^2+s)(m_A^2-m_B^2+s)\pm\frac{1}{2s}\sqrt{\lambda(s,m_i^2,m_j^2)\lambda(s,m_A^2,m_B^2)},
\ee 
and $\lambda(x,y,z)=x^2+y^2+z^2-2xy-2xz-2yz$ is the K\"all\'en function. For identical particles in the final state, an additional symmetry factor $1/2$ is included. 

\bibliography{Bibliography}
\end{document}